\documentclass[11pt]{article}
\usepackage{authblk}
\usepackage{fullpage}
\usepackage{graphicx}
\usepackage[font=small,labelfont=bf]{caption}
\usepackage{subcaption}
\usepackage{amssymb,amsmath}
\usepackage{soul}
\usepackage[T1]{fontenc}
\usepackage{siunitx}
\usepackage[version=3]{mhchem}
\usepackage{xr}
\usepackage{bm,bbm}
\usepackage{pdfpages}
\usepackage{booktabs}
\usepackage{float}
\usepackage{graphicx}
\usepackage{dcolumn}
\usepackage{color}
\usepackage{tikz}
\usepackage{setspace}
\usepackage{cancel}
\usepackage[title]{appendix}
\usepackage{float}
\usepackage{braket}
\usepackage{comment}
\usepackage[unicode=true]{hyperref}
\hypersetup{colorlinks=true,
            citecolor=blue,
            linkcolor=blue}

\usepackage{setspace}
\usepackage{verbatim}

\usepackage{natbib}
\numberwithin{equation}{section}

\floatname{algorithm}{Algoritmo}

\makeatletter

\newcommand{\hypgeo}[2]{%
  {\vphantom{F}}_{#1}\kern-\scriptspace F_{#2}%
}

\newcommand\approxsim{\mathchoice
  {\@approxsim {\displaystyle}      {1ex} }
  {\@approxsim {\textstyle}         {1ex} }
  {\@approxsim {\scriptstyle}       {.7ex}}
  {\@approxsim {\scriptscriptstyle} {.5ex}}}
\newcommand\@approxsim[2]{%
  \mathrel{%
    \ooalign{%
      $\m@th#1\sim$\cr
      \hidewidth$\m@th#1.$\hidewidth\cr
      \hidewidth\raise #2 \hbox{$\m@th#1.$}\hidewidth\cr
    }%
  }%
}

\newcommand{\bo}{\raise-1mm\hbox{\Large$\Box$}}

\begin{document}
\title{Pairwise encounter rates between range-resident animals with interdependent movement}

\author[1,2]{Zihao Liu}
\author[3]{Rafael Menezes}
\author[1,3,4,*]{Ricardo Martinez-Garcia}
\linespread{1}

\affil[1]{\small Center for Advanced Systems Understanding (CASUS) -- Helmholtz-Zentrum Dresden-Rossendorf (HZDR), Germany}

\affil[2]{\small University of Göttingen, Faculty of Physics, Göttingen, Germany}

\affil[3]{\small ICTP South American Institute for Fundamental Research \& Instituto de F\'isica Te\'orica, Universidade
Estadual Paulista - UNESP, Brazil}
\affil[4]{Department of Ecology, Institute of Biosciences, University of São Paulo, São Paulo, Brazil }

 \affil[*]{Corresponding author: r.martinez-garcia@hzdr.de}

 \date{}
 
\maketitle

\begin{abstract}

Encounters between individuals drive a wide range of ecological processes, linking individual movement to population-level dynamics. Many animals are range resident and use a limited region of space during their daily activities. The Ornstein-Uhlenbeck (OU) process is a standard model for this behavior. OU-based encounter models assume that individuals move independently around a single center, which yields unimodal utilization distributions and a mean encounter rate that depends only on their stationary space use. However, animals often have multimodal utilization distributions and can approach or avoid one another, making their movements interdependent. Here, we extend the OU model to incorporate distance-dependent attractive and repulsive movement responses acting within a finite range. Combining analytical calculations with individual-based simulations, we investigate how these responses shape the stationary pairwise distance distribution and the resulting mean encounter rate. Our results show that movement responses can generate multimodal patterns of space use and introduce a dependence of the mean encounter rate on movement timescales, in addition to their spatial distributions.

\end{abstract}

\section{Introduction}

Encounters between organisms are the building block through which population and community-level dynamics emerge from individual-level behaviors. Many ecological interactions, including a predator catching a prey, two competitors meeting at a resource patch, a parasite reaching a susceptible host, or an invader colonizing a new range, involve encounters in space and time. Such encounters may occur directly between organisms or between organisms and shared resources \citep{lotka_1932,akjouj2024complex,bunin2017ecological,poley2023generalized,dercole2016ecology,fagan2026,hutchinson2007use}. However, most models of population and community dynamics still describe these interactions through the law of mass action, an encounter model borrowed from chemical kinetics more than a century ago \citep{voit2015150}. In this framework, the encounter rate between two types of individuals is proportional to the product of their densities, with a single constant capturing all the spatial and behavioral details that determine how they come into contact. This approximation assumes that movement rapidly mixes individuals throughout the environment, so that encounter rates depend only on average densities.

Many real-world systems violate these assumptions. A particularly important example is encounters among range-resident animals, whose movements remain limited in space rather than exploring the environment uniformly \citep{burt1943territoriality,borger2008there}. In this scenario, encounter rates depend not only on average densities but also on the degree of home-range overlap. Previous work has shown that range residency can substantially modify encounter statistics and population dynamics relative to the classical law of mass action \citep{martinez2020range,menezes2025range,surendran2026}, and shape wildlife-landscape interactions in applied ecological settings \citep{de2025animal}. However, these studies assume that individuals move independently, leaving the effects of direct inter-individual movement responses on encounter statistics largely unexplored.

This assumption is unlikely to hold in many animal systems. Individuals may be attracted to one another through mating, social affiliation, or leadership, while they may also repel or avoid one another because of competition, territoriality, or predator-avoidance behavior. Indeed, a substantial body of work in ecology has provided evidence for individual-level movement responses between animals by analyzing animal movement trajectories \citep{kambayashi2011inferring,schlagel2019estimating,fujii2021learning}. Nevertheless, mathematical models describing the interdependent movement of range-resident individuals remain scarce. One possible extension of the Ornstein-Uhlenbeck framework to such individuals is to formulate their joint movement as a higher-dimensional multivariate process \citep{blackwell1997random}. However, in the standard multivariate Ornstein-Uhlenbeck setting, inter-individual movement responses necessarily enter through linear coupling of positions, which limits the range of movement responses that can be represented. Another continuous-time approach models multiple individuals as being attracted to a latent leading point whose movement follows an Ornstein-Uhlenbeck process \citep{niu2016modeling}. In this framework, individuals become dependent because they all track the same moving attractor, not because followers respond to each other's movement. A shared attractor can therefore only produce positive correlations between the positions of different individuals. Despite these efforts, none of these studies has focused on developing encounter statistics in the presence of movement responses.

We extend the Ornstein-Uhlenbeck framework so that individuals respond directly to each other's movement, and we derive the encounter rates that follow from these interactions. Specifically, we consider both reciprocal movement responses, such as mutual attraction or repulsion, and one-way movement responses, such as leader-follower coupling, predator-prey chasing, and forager-resource search. We combine analytical theory and stochastic simulations to quantify how these movement responses reshape the distribution of inter-individual distances and encounter statistics. By linking interdependent movement to encounter rates, our results provide a mechanistic route for incorporating inter-individual dependence into population-level models. Although animal movement provides our primary motivation, the same modeling structure is more general and may also apply to systems in which agents respond to one another while moving around focal locations, including examples from economics and the social sciences 
\citep{hegemann2011geographical,nordio2017belief,nordio2019opinion,garnier2013large,kwak2013collective,boldrini2010hcmm,belik2011natural}. We return to these broader implications in the final discussion section.

\section{Methods}\label{sec:methods}

\subsection{The Mean Encounter Rate}

We quantify encounter rates between a pair of organisms in a dyadic framework \citep{martinez2020range, Gurarie2012,surendran2026}, which can then be readily upscaled to the population level \citep{menezes2025range, wiegand_consequences_2021}. We treat encounters as doubly stochastic processes, such that an encounter occurs probabilistically only when the distance $r$ between two individuals, itself a stochastic process, is below a threshold $q$. We assume that encounters follow a Poisson process with intensity $\gamma \Phi(r)$. The encounter parameter $\gamma$, which has dimensions of area per unit time \citep{martinez2020range}, is distributed over the region $r \leq q$ according to a spatial probability density function $\Phi(r)$, which also serves as an encounter kernel that forbids encounters when $r>q$ \citep{Gurarie2012}. For simplicity, we use a top-hat encounter kernel in all our calculations

\begin{equation}
    \Phi(r)=
\begin{cases}
\dfrac{1}{\pi q^2} & r \le q,\\
0 & r > q.
\end{cases}
\label{encounter kernel}
\end{equation}

Setting a finite-range encounter kernel explicitly separates co-location from a biologically relevant encounter. This separation allows us to explore a continuous range of encounter scenarios, from encounters that occur as soon as two individuals are close enough (strong, or hard, encounters), $\gamma \rightarrow \infty$, to encounters that require the two individuals to remain close for long enough on average (weak, or soft, encounters), $\gamma \rightarrow 0$ \citep{Gurarie2012,hutchinson2007use}. 

Under the assumptions described above, the probability that an encounter occurs in the vanishingly small interval $[t,t+dt]$ is 
\begin{equation}
P\left(E \text{ in } [t,t+dt]\right)
\approx
\gamma\,\Phi(r)\,dt
=
\mathcal{E}(r)\,dt,
\end{equation}

\noindent where \(\mathcal{E}(r)\) is called the instantaneous encounter rate and it is a dichotomous random variable switching between its two possible values $\lbrace 0,\, \gamma/\pi q^2 \rbrace$, according to the statistics of the distance between individuals.

We characterize this random variable by considering its average over an ensemble of independent realizations of the movement process

\begin{equation}
    \tilde{\mathcal{E}} = \int_0^\infty \mathcal{E}(r)\, p(r)\, dr = \frac{\gamma}{\pi q^2} \int_0^q\, p(r)\, dr.\label{mean rate}
\end{equation}

\noindent Writing the stationary distribution $p(r)$ in terms of the joint stationary density of the two positions, $P(\mathbf{X}_1,\mathbf{X}_2)$, gives an equivalent form of Eq.~\eqref{mean rate},
\begin{equation}
    \tilde{\mathcal{E}} = \gamma \int\!\!\int \Phi\left(|\mathbf{X}_2-\mathbf{X}_1|\right) P(\mathbf{X}_1,\mathbf{X}_2)\, d\mathbf{X}_1\, d\mathbf{X}_2 .
    \label{mean rate joint}
\end{equation}
When the two individuals move independently, the mean encounter rate in Eq.~\eqref{mean rate} can also be computed from the overlap of their individual utilization distributions \citep{noonan2021estimating}. Movement responses couple the positions of the two individuals, and the utilization distributions alone no longer determine the mean encounter rate. Importantly, because the movement models we are considering are ergodic (Appendix~\ref{proof ergodic}), we can equivalently obtain the stationary mean encounter rate by time-averaging a single sufficiently long trajectory \citep{GarciaDeFigueiredo2025}, facilitating the application of our theoretical results to estimating encounter rates from individual tracking data.

\subsection{A general framework for non-independent range-resident movement}

\subsubsection{The Ornstein-Uhlenbeck movement model}

The Ornstein-Uhlenbeck (OU) stochastic process is a well-established and empirically supported model for range-resident movement \citep{blackwell1997random,noonan2019comprehensive}. It consists of a drift-diffusion process biased by a linear restoring term toward a fixed center

\begin{equation}
    d\mathbf{X}(t) = -\frac{1}{T}\,(\mathbf{X}(t) - \bm{R_\lambda})\,dt + g\,d\mathbf{W}(t),\label{ou}
\end{equation}

\noindent where \(\mathbf{X}(t)\) denotes the individual's location, \(\bm{R_\lambda}\) is the attraction center of the linear restoring term, \(T\) characterizes the timescale over which the drift pulls $\mathbf{X}(t)$ back to \(\bm{R_\lambda}\), and \(\mathbf{W}(t)\) is a standard two-dimensional Wiener process with intensity modulated by \(g\). We have assumed that movement parameters $T$ and $g$ are identical in the $x$- and $y$-directions. Due to the linearity of the drift term, this standard Ornstein--Uhlenbeck equation can be analytically solved, and the resulting stationary distribution of \(\mathbf{X}(t)\) is Gaussian with mean \(\bm{R_\lambda}\) and variance \(\sigma^2 = g^2 T / 2\), implying that the individual's location distribution is peaked at $\bm{R_\lambda}$ and spreads outward isotropically.

These parameters and variables have a direct ecological interpretation \citep{Fleming2015}. The attraction center $\bm{R_\lambda}$ represents the individual's home-range center, and $T$ is the home-range crossing time, characterizing the temporal persistence of the individual's excursions away from its home-range center. $g$ modulates the intensity of the exploratory motion an individual exhibits independent of its tendency to return to the home-range center. Ecologically, it captures the animal's movement over short time scales, quantifying how much area it covers via unbiased, random movement (searching, local foraging excursions) before the restoring drift toward $\bm{R_\lambda}$ becomes relevant.

The home range size is defined in terms of a quantile of the long-term probability distribution function of $\mathbf{X}(t)$, typically as the area containing $95\%$ of its long-term space use \citep{getz2007locoh,silva2022autocorrelation}. For the Gaussian stationary distribution solution of Eq.\,\eqref{ou}, this quantile, and therefore the home-range size, is set entirely by $\sigma$, which allows us to use $\sigma$ as a proxy for home-range size throughout the manuscript \citep{martinez2020range}.

Considering the ecological interpretation of the OU movement parameters, and to make the separation between characteristic time and spatial scales explicit, it is more convenient to write Eq.\,\eqref{ou} in terms of  $\sigma^2$ and $T$ as
\begin{equation}
    d\mathbf{X}(t) = -\frac{1}{T}\,(\mathbf{X}(t) - \bm{R_\lambda})\,dt + \sqrt{\frac{2\sigma^2}{T}}\,d\mathbf{W}(t) \label{ou2}.
\end{equation}

\subsubsection{Accounting for interdependent movement through pairwise response functions}
\label{Accounting for non-independent movement}

Encounter theory for OU movement has been developed for encounters between pairs of individuals \citep{martinez2020range}, between a range-resident organism and linear infrastructure \citep{de2025animal}, and extended to account for directional persistence in velocity \citep{surendran2026}. In all these cases, however, individuals are assumed to move independently of each other or of the presence of infrastructure. Our goal here is to relax this independence assumption. In this section, we therefore extend the baseline OU movement model by incorporating pairwise movement responses.

We consider two individuals at positions $\mathbf{X}_1(t)$ and $\mathbf{X}_2(t)$, and assume the movement response between them acts along the radial direction connecting the two individuals. We define the pairwise distance as $r=|\mathbf{X}_2(t)-\mathbf{X}_1(t)|$ and the corresponding unit radial vector from individual 1 to individual 2 as $\mathbf{e}=(\mathbf{X}_2(t)-\mathbf{X}_1(t))/r$ for $r>0$. At $r=0$, where the radial direction is undefined, we set $\mathbf{e}=\mathbf{0}$ and hence the movement response terms become 0. We further assume that the response strength depends only on the pairwise distance $r$. We denote by $f_{12}(r)$ the response strength experienced by individual 1 due to the presence of individual 2, and by $f_{21}(r)$ that experienced by individual 2 due to the presence of individual 1. For $r>0$, the unit vector $\hat{\mathbf{f}}_{ij}(r)$ specifies the direction of the corresponding movement response, which is collinear with $\mathbf{e}$ and may point either parallel or antiparallel to it. Thus, $\hat{\mathbf{f}}_{ij}(r)=\pm\mathbf{e}$, with the sign determined by whether the movement response is attractive or repulsive. For example, $\hat{\mathbf{f}}_{12}(r)\cdot\mathbf{e} = 1$ represents attraction of individual 1 toward individual 2, whereas $\hat{\mathbf{f}}_{12}(r)\cdot\mathbf{e} = -1$ represents repulsion. We note that these movement response terms represent behavioral or statistical movement responses rather than physical forces, and therefore they need not satisfy Newton's third law. Under this formulation, the coupled SDEs for $\mathbf{X}_1(t)$ and $\mathbf{X}_2(t)$ are given by

\begin{align}
d\mathbf{X}_1(t) &= -\frac{1}{T_1}\,\mathbf{X}_1(t)\,dt + (\hat{\mathbf{f}}_{12}(r) \cdot \mathbf{e})f_{12}(r)\mathbf{e}\,dt + \sqrt{\frac{2{\sigma_{1}}^2}{T_1}}\,d\mathbf{W}_1(t), \label{eq:base1}\\
d\mathbf{X}_2(t) &= -\frac{1}{T_2}\,(\mathbf{X}_2(t) - \bm{R_\lambda})\,dt +(\hat{\mathbf{f}}_{21}(r) \cdot \mathbf{e}) f_{21}(r)\mathbf{e}\,dt + \sqrt{\frac{2{\sigma_{2}}^2}{T_2}}\,d\mathbf{W}_2(t), \label{eq:base2}
\end{align}

\noindent where the origin is chosen as the home-range center of individual 1, $\bm{R_\lambda}$ is the home-range center of individual 2 and \(\mathbf{W}_1(t)\) and \(\mathbf{W}_2(t)\) are independent two-dimensional standard Wiener processes. Throughout this paper, we denote the distance between the two home-range centers by $R_\lambda$.

To keep the framework as general as possible, we only require $f_{12}(r)$ and $f_{21}(r)$ to be measurable and bounded for $r \geq 0$. These assumptions are required in the ergodicity proof presented in Appendix~\ref{proof ergodic}. By imposing only these conditions, we broaden the class of response functions suitable for describing movement responses in our framework. However, evaluating the analytical predictions and performing individual-based simulations require a concrete functional form. We consider a response function $f_{ij}(r)$

\begin{equation}
f_{ij}(r)=
\begin{cases}
\dfrac{\sigma_i}{T_i}\,\kappa\,e^{-r/l} & r\le l_0,\\[6pt]
0 & r>l_0,
\end{cases}
\label{f(r) reci}
\end{equation}

\noindent representing a finite-range movement response between the two individuals that acts only when the separation \(r\) is smaller than a cutoff distance \(l_0\), and vanishes otherwise. Within this response range \(l_0\), the response strength decays exponentially with distance, with a characteristic decay length \(l\) from a maximum value \(\kappa \sigma_i/T_i\). Although \(l\) and \(l_0\) may differ between individuals, we assume both have the same values for simplicity. The prefactor \(\sigma_i/T_i\) ensures that the response strength is defined on the same scale as the intrinsic Ornstein-Uhlenbeck drift, whose typical magnitude is \(\sigma_i/T_i\). Normalizing by this scale enables us to quantify response strength relative to the natural scales of movement using a single dimensionless parameter, \(\kappa\). This provides a unified measure of attraction and repulsion that is independent of organisms' intrinsic movement scales, allowing movement responsiveness to be compared across taxa. This scaling also has a plausible biological interpretation: both home-range restoration and attraction or repulsion represent movement responses expressed by the same individual. We therefore assume that individuals with the same dimensionless responsiveness $\kappa$ exhibit movement responses of comparable strength relative to their own intrinsic movement dynamics.

In the following sections, we explore how introducing this movement response term causes the encounter rate to deviate from the baseline hypothesis of independent Ornstein-Uhlenbeck movement. Because analytical solutions are in general not available for the nonlinear response functions in Eq.\,\eqref{f(r) reci}, we first focus on a set of scenarios that are both ecologically relevant and mathematically tractable due to the specific structure they impose on the coupled SDEs \eqref{eq:base1}-\eqref{eq:base2}. These include encounters between a mobile, range-resident forager and a sessile target, such as a grazer looking for food patches; encounters between two mobile agents with the same home-range crossing time, relevant to scenarios such as leader–follower behavior; and encounters between two mobile agents with identical diffusion coefficients and reciprocal movement responses, relevant to scenarios such as aggregation or mutual avoidance between individuals. Then, we consider cases where analytical solutions are not available and use numerical simulations of simple unidirectional movement responses to demonstrate how movement responses couple the effects of individuals' spatial and temporal movement characteristics on the mean encounter rates.

\section{Results}\label{sec:results}

\subsection{Encounters between a moving searcher and a sessile target}

We first consider encounters between a moving searcher and a sessile target, such as an animal searching for stationary food resources, including fruits or plants. In this case, we fix the sessile target at the origin, such that $\mathbf{X}_1(t)=(0,0)$, while the position of the moving searcher, $\mathbf{X}_2(t)$, evolves according to Eq.\,\eqref{eq:base2}. Under these assumptions, $\mathbf{e}=\mathbf{X}_2(t)/r$ for $r>0$. 

\begin{figure}[!htb]
    \centering
    \includegraphics[width=0.98\textwidth]{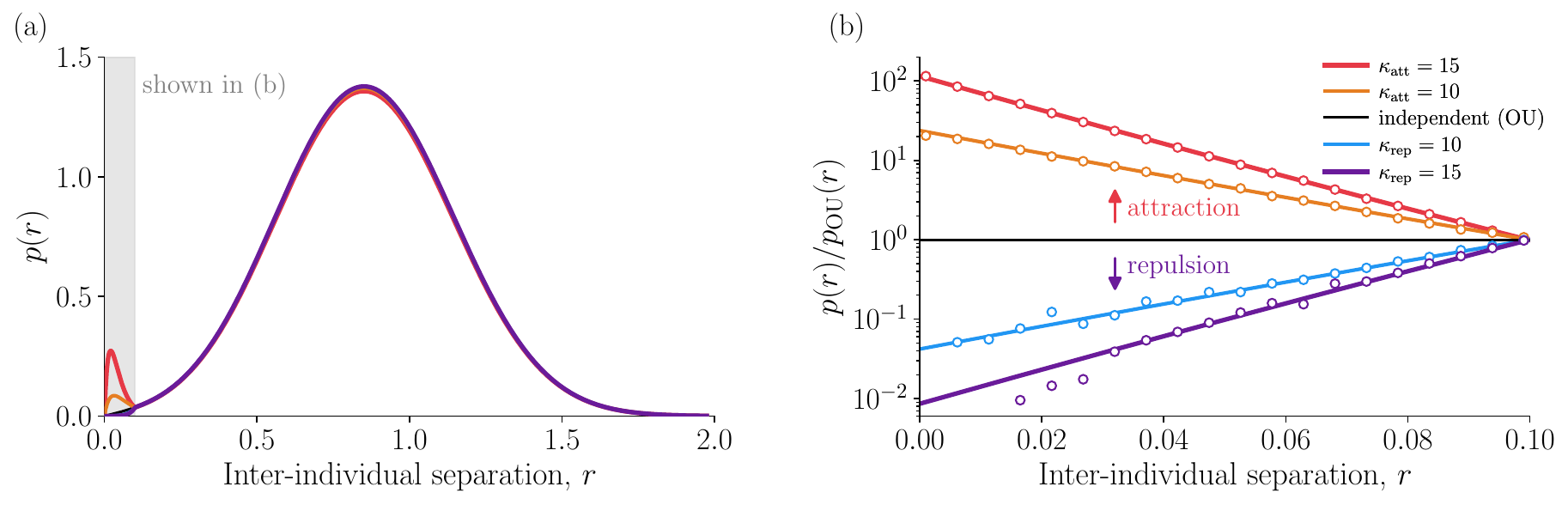}
    \caption{Probability distribution of inter-individual separation $p(r)$ under attractive and repulsive movement responses. (a) Full distributions, with the independent Ornstein--Uhlenbeck (OU) case shown as a reference. The shaded region indicates the response range $r<l_0=0.1$. (b) Enlarged view of the shaded region in (a), showing the ratio of the probability density $p(r)$ to that under independent OU movement, $p_{\mathrm{OU}}(r)$, on a logarithmic scale. Open circles show the corresponding simulation results, estimated using local sampling windows of width $0.002$. The simulations were run for $100$ time units across $10$ million independent realizations, with initial conditions sampled from the stationary OU distribution of the moving searcher. The system parameters are \(T_2=5\), \(\sigma_2=0.3\), \(l_0=0.1\), \(R_\lambda=0.8\), and \(l=1\).}
    \label{fig:p(r) combined}
\end{figure}

In this case, the stationary distribution $p(r)$ admits an analytical solution (see Appendix~\ref{appendix A}):

\begin{align}
p(r)
&= C\, r\,
\exp\!\left[
-\frac{r^2}{2\sigma_2^2}
+ 
\frac{T_2}{\sigma_2^2}\int_0^r (\hat{\mathbf{f}}_{21}(s) \cdot \mathbf{e})f_{21}(s)\,ds
\right]
I_0\!\left(
\frac{R_\lambda r}{\sigma_2^2}
\right),
\label{prey stationary}
\end{align}

\noindent where \(C\) is a normalization constant and \(I_0\) denotes the modified Bessel function of the first kind of order zero. Fig.~\ref{fig:p(r) combined} (b) shows that the analytical predictions agree closely with the simulation results over most of the range. The main discrepancy occurs at small $r$ under repulsive movement responses. In this region, $p(r)$ is of the order of $10^{-4}$, while the bin width is of the order of $10^{-3}$. Therefore, even with $10^7$ simulated samples, the expected number of observations within each bin is only of order one, making the numerical estimate particularly sensitive to noise.

The effect of response strength is markedly asymmetric between attraction and repulsion, as shown in Fig.~\ref{fig:p(r) combined} (a). Under attractive movement responses, the peak of $p(r)$ within the response range increases sharply with $\kappa$, whereas under repulsive movement responses, increasing the response strength produces only a minor change in the shape of $p(r)$ for $r>l_0$. This asymmetry can be understood in terms of probability-mass redistribution. Attraction draws probability mass into the region $r<l_0$, allowing a pronounced accumulation as the movement response becomes stronger. Repulsion, by contrast, can only redistribute the probability mass that was initially present within $r<l_0$ to larger separations. If this probability mass is already small in the absence of movement responses, increasing the repulsive strength can therefore produce only a limited change in the distribution outside the response range.

Furthermore, this result shows a fundamental difference between our model and the OU model. The stationary distribution of an OU process is necessarily unimodal, even when multiple linear restoring terms act simultaneously toward different attraction centers, as their combined effect is equivalent to a single restoring term toward an effective center \citep{blackwell1997random}. In contrast, incorporating movement responses into our model allows for a bimodal stationary distribution, which could potentially be generalized to multimodal distributions in the presence of multiple sessile targets. Since multimodal patterns of space use have been widely documented in nature \citep{kasahara2020rice,moskat2019bimodal,young2025gps}, our model can capture a broader range of space utilization patterns observed by mechanistically modeling how animals change their movement behavior in the presence of key resources.

Having characterized how the movement responses modify the probability distribution of the pairwise separation, we now examine how these changes are reflected in the mean encounter rate defined in Eq.\,\eqref{mean rate}. A first important property of the mean encounter rate in this setting is that it is independent of $T$. This follows from Eq.\,\eqref{f(r) reci}, where the movement response term $f(r)$ is inversely proportional to $T$. In the expression for $p(r)$ in Eq.\,\eqref{prey stationary} (with the subscripts omitted for simplicity), the factor $\frac{T}{\sigma^2}\int_0^r f(s)\,ds$ therefore contains a prefactor $T/\sigma^2$ whose $T$-dependence is exactly canceled by that of $f(r)$. Consequently, varying $T$ does not alter $p(r)$ and hence does not affect the mean encounter rate. We now turn to the remaining parameters, $R_\lambda$, $l_0$, $\sigma_2$, and $q$, to investigate how each of them affects the mean encounter rate.\\

\begin{figure}[!htbp]
    \centering
    \includegraphics[width=0.98\textwidth]{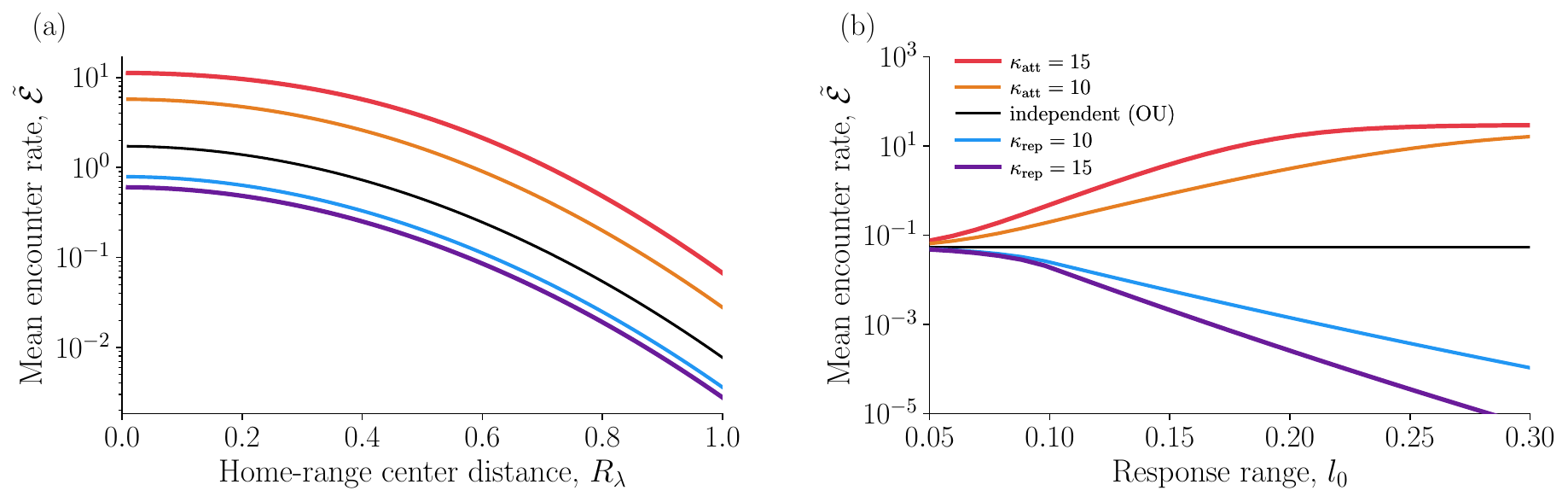}
    \caption{Mean encounter rate $\tilde{\mathcal{E}}$ for different values of $\kappa$ as a function of (a) the distance between the home-range centers $R_\lambda$ and (b) the response range $l_0$. The fixed parameter values are $T_2=5$, $\sigma_2=0.3$, $l=1$, $\gamma = 1$ and $q=0.1$, with $l_0=0.1$ in (a) and $R_\lambda=0.8$ in (b).}
    \label{fig:encounter sessile 1}
\end{figure}

\noindent \textbf{Distance between home-range centers and response range.} Fig.~\ref{fig:encounter sessile 1} shows a monotonic dependence of the mean encounter rate \(\tilde{\mathcal{E}}\) on $R_\lambda$ and $l_0$ for both attractive and repulsive movement responses. The dependence of \(\tilde{\mathcal{E}}\) on $R_\lambda$ is consistent with that of independent OU motion \citep{martinez2020range}. As $R_\lambda$ increases, the two individuals come within the response range less often, and all encounter rates tend to zero. Because the movement-response term in Eq.~\eqref{prey stationary} is bounded and independent of $R_\lambda$, the difference between the logarithms of the encounter rates with and without movement responses is bounded independently of $R_\lambda$. Therefore, the encounter rates remain of the same asymptotic order over the whole range of $R_\lambda$ (Fig.\,\ref{fig:encounter sessile 1} (a)).

For attractive movement responses, the mean encounter rate $\tilde{\mathcal{E}}$ initially increases rapidly with the response range $l_0$ before gradually saturating. This is because extending the response range shifts an increasing fraction of the stationary probability mass toward smaller pairwise distances, thereby increasing the probability of finding the two individuals within the encounter range $r<q$. Once most of the probability mass is concentrated within this range, the encounter rate approaches its upper bound, and further increases in $l_0$ have little additional effect.

For repulsive movement responses, the mean encounter rate initially decreases slowly because only a small fraction of the probability mass is affected by the movement responses. As $l_0$ increases further, repulsion affects a larger fraction of the distribution, resulting in a more rapid decrease in the encounter rate.\\

\noindent \textbf{Encounter range.} Using the results we derived in Appendix \ref{appendix C}, the mean encounter rate for the sessile-target case can be approximated to first order in $q$ in the small-$q$ limit as

\begin{equation}
    \tilde{\mathcal{E}}(q)=\frac{C \gamma}{\pi}\left(\frac{1}{2}+\frac{a}{3}q\right)+O(q^2), \qquad a=\frac{\kappa}{\sigma_2}\left(\hat{\mathbf{f}}_{21}\cdot\mathbf{e}\right).
\end{equation}

\begin{figure}[!htbp]
    \centering
    \includegraphics[width=0.98\textwidth]{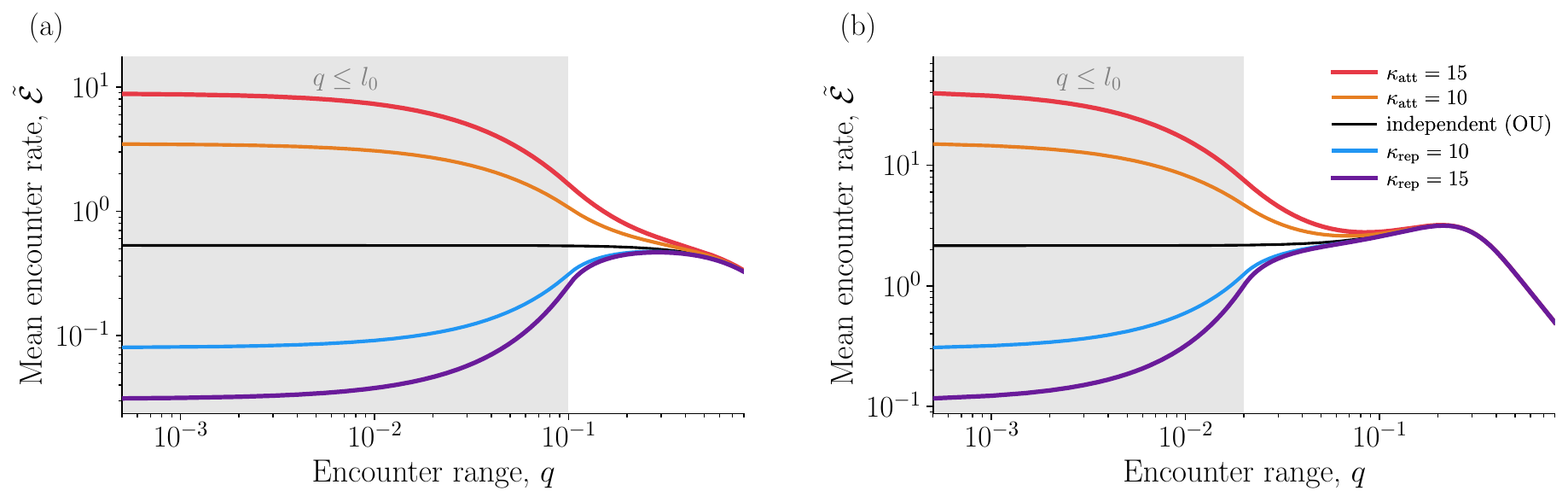}
    \caption{Mean encounter rate $\tilde{\mathcal{E}}$ for different values of $\kappa$ as a function of the encounter range $q$, on logarithmic axes. The shaded region marks $q \leq l_0$. The parameter values are $T_2=5$, $l=1$ and $\gamma=1$, with $\sigma_2=0.5$, $l_0=0.1$ and $R_\lambda=0.3$ in (a), and $\sigma_2=0.1$, $l_0=0.02$ and $R_\lambda=0.2$ in (b).}
    \label{fig:encounter sessile 2}
\end{figure}

Therefore, for attractive movement responses, $a<0$, and $\tilde{\mathcal{E}}$ initially decreases with increasing $q$, whereas for repulsive movement responses, $a>0$, and $\tilde{\mathcal{E}}$ initially increases with $q$. As shown in Fig.~\ref{fig:encounter sessile 2}, in the large-$q$ limit, all cases exhibit the same behavior as the pure OU case, with $\tilde{\mathcal{E}}$ decreasing as $1/q^2$. This follows from the top-hat encounter kernel defined in Eq.\,\eqref{encounter kernel}. Once the encounter range $q$ is sufficiently large to cover essentially all of the probability mass, changes in the shape of the probability density function induced by the movement responses no longer affect the mean encounter rate, while the instantaneous encounter rate $\mathcal{E}(r)$ decreases as $1/q^2$.

At intermediate values of $q$, the dependence of the mean encounter rate on $q$ varies across different system configurations. In the two examples shown here, for attractive movement responses, $\tilde{\mathcal{E}}(q)$ decreases monotonically with $q$ in Fig.~\ref{fig:encounter sessile 2} (a), whereas in Fig.~\ref{fig:encounter sessile 2} (b), it reaches a local minimum before increasing with $q$. To investigate the mechanism underlying these different behaviors, we write the derivative of $\tilde{\mathcal{E}}(q)$ with respect to $q$:

\begin{equation}
    \frac{d\tilde{\mathcal{E}}(q)}{dq} = \frac{\gamma}{\pi q^3}\left[qp(q)-2\int_0^q p(r)\,dr\right].
    \label{encounter rise derivative}
\end{equation}

For $\tilde{\mathcal{E}}$ to increase with $q$ for attractive movement responses, its derivative with respect to $q$ must be positive, which requires

\begin{equation}
\frac{p(q)}{2 \pi q} > \frac{\int_0^q p(r) \,dr}{\pi q^2},
\label{encounter rise criteria}
\end{equation}
where we have divided both terms within the square brackets of Eq.\,\eqref{encounter rise derivative} by $2\pi q^2$, such that the left-hand side represents the mean spatial probability density in the infinitesimally thin annulus added as the encounter radius increases from $q$ to $q+dq$, while the right-hand side represents the mean spatial probability density within the original encounter region.

Although the turning point $q^*$ cannot be determined analytically, the inequality above provides insights into the conditions under which such a turning point may arise. Recall from Fig.~\ref{fig:p(r) combined} that, for attractive movement responses, the typical shape of $p(r)$ is characterized by a peak within the response range $r<l_0$, together with a second peak around $r\approx R_\lambda$ arising from the underlying OU motion. When $R_\lambda$ is relatively small and the system has a larger response range $l_0$, a substantial fraction of the probability mass is concentrated near the target. As $q$ increases beyond the response-driven peak and traverses the low-density region between the two peaks, the encounter region expands while gaining relatively little additional probability mass. As a result, the average spatial probability density in the newly added annulus remains below that within the encounter region, and $\tilde{\mathcal{E}}(q)$ decreases monotonically with $q$, as shown in Fig.~\ref{fig:encounter sessile 2} (a).

In comparison, when the parameters are adjusted, for example with a much smaller response range $l_0$, such that the response-driven peak near the origin becomes less pronounced and a larger fraction of the probability mass is concentrated around the home-range center, increasing $q$ progressively brings the boundary of the encounter region closer to areas of high probability density associated with the underlying OU motion. At some intermediate values of $q$, the average spatial probability density in the newly added annulus exceeds that within the encounter region, satisfying  Eq.\,\eqref{encounter rise criteria}. As a result, $\tilde{\mathcal{E}}(q)$ reaches a local minimum at $q=q^*$ and subsequently increases with $q$, as observed in Fig.~\ref{fig:encounter sessile 2} (b).

The same reasoning also applies to repulsive movement responses. More importantly, the analytical results provide insight into the mechanisms underlying the non-monotonic dependence of the encounter rate on the encounter range. This allows us to anticipate the parameter regimes in which such behavior may emerge and, conversely, to design system configurations that promote or suppress this behavior under either attractive or repulsive movement responses.\\

\begin{figure}
    \centering
    \includegraphics[width=0.98\textwidth]{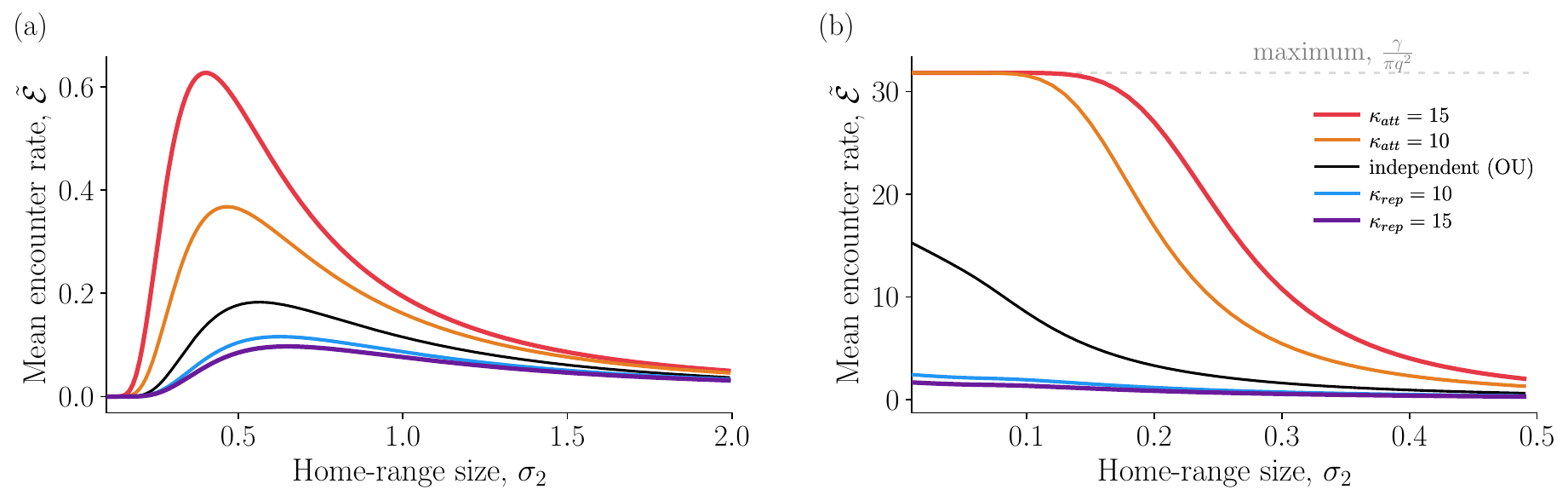}
    \caption{Mean encounter rate $\tilde{\mathcal{E}}$ for different values of $\kappa$ as a function of the home-range size $\sigma_2$ of the moving individual. The parameter values are $T_2=5$, $l=1$, $l_0=0.1$, $\gamma=1$ and $q=0.1$, with $R_\lambda=0.8$ in (a) and $R_\lambda=0.1$ in (b). The gray dashed line in (b) indicates the maximum possible mean encounter rate, $\gamma/(\pi q^2)$.}
    \label{fig:encounter sessile 3}
\end{figure}

\noindent \textbf{Home-range size.} The dependence of the average encounter rate on the home-range size $\sigma_2$ of the moving individual exhibits a non-monotonic trend in Fig.~\ref{fig:encounter sessile 3} (a). As $\sigma_2$ increases, the mean encounter rate first rises to a maximum and then declines toward zero. When $\sigma_2$ is too small, the spatial distribution of the individual is strongly concentrated around its home-range center, resulting in only limited overlap with the target and hence a low encounter rate. On the other hand, when $\sigma_2$ is too large, the individual is distributed over a much broader spatial region, leading to a low probability density in the vicinity of the target and hence a reduced encounter rate. Therefore, there exists an optimal home-range size $\sigma_2^*$ that maximizes the mean encounter rate.

It is also noteworthy that, as the movement response shifts from repulsive to attractive, the optimal $\sigma_2^*$ shifts toward smaller values. Under strong repulsive movement responses, a relatively large $\sigma_2$ is required for stochastic motion to overcome the repulsive barrier and bring the individual sufficiently close to the target. This requirement decreases for attractive movement responses, which facilitate motion toward the target and therefore shift the optimal $\sigma_2^*$ to smaller values. Apart from this shift, the peak in $\tilde{\mathcal{E}}$ becomes progressively higher and narrower, indicating that the mean encounter rate becomes increasingly sensitive to deviations from the optimal $\sigma_2^*$.

In addition, when the separation between the home-range centers is reduced to a sufficiently small value, the non-monotonic dependence of $\tilde{\mathcal{E}}$ on $\sigma_2$ disappears, as shown in Fig.~\ref{fig:encounter sessile 3} (b). In this case, the searcher is already close to the target, so increasing $\sigma_2$ is no longer needed for the searcher to reach it. Instead, increasing $\sigma_2$ only spreads out the stationary distribution of the searcher–target distance, thereby reducing the probability of encounter and the mean encounter rate.

Moreover, for $\kappa_{\mathrm{att}}=10$ and $15$, the mean encounter rate plateaus over a range of small $\sigma_2$. At such a small $R_\lambda$, as $\sigma_2$ increases from zero, most of the probability mass of $p(r)$ is captured by strong attractive movement responses and remains within the encounter range $r<q$. Therefore, those $\sigma_2$ values would yield approximately the same $\tilde{\mathcal{E}}$ under our top-hat encounter kernel $\Phi(r)$. Such an extended plateau is absent in the classical OU model, reflecting how attractive movement responses can buffer encounter rates against home-range size variability.

\subsection{Encounters between two moving organisms}

So far, using the scenario of a moving searcher and a sessile target, we have demonstrated how attractive and repulsive movement responses shape the probability distribution $p(r)$ of the searcher–target separation, and how the mean encounter rate $\tilde{\mathcal{E}}$ is affected by their spatial configuration, characterized by $R_\lambda$, as well as by parameters associated with movement and encounter processes, including $q$, $l_0$, and $\sigma_2$. These results also apply qualitatively to other scenarios, including those in which both individuals are moving. This is because the underlying effects of the movement responses remain unchanged: attractive movement responses generate an accumulation of probability mass within the response range while repulsive movement responses deplete probability mass in this region. Interestingly, the additional peak induced by attractive movement responses resembles those observed in pairwise-distance distributions of moving animals \citep{brand2025ecological,kononowicz2025spatio,terada2024bimodal}, further demonstrating the ability of our model to capture patterns that cannot be reproduced by the classical OU model. Therefore, in the following sections, rather than repeating the full analysis for each scenario as in the previous section, we present the analytical solution where available and focus only on any qualitative differences from the sessile-target case.

\subsubsection{Bi-directional movement responses}

When both individuals are moving and responding to each other, as described by Eqs.\,\eqref{eq:base1} and \eqref{eq:base2}, an analytical solution for the stationary distance distribution $p(r)$ is generally unavailable. Nevertheless, as shown in Appendix~\ref{appendix A}, analytical solutions can be obtained under certain conditions.

One such case arises when the two individuals exert reciprocal movement responses of equal magnitude, $f_{12}(r)=f_{21}(r)=f(r)$, acting in opposite directions, and have the same ratio $T_1/\sigma_1^2=T_2/\sigma_2^2$. Under these conditions, the stationary distance distribution takes the form

\begin{equation}
p(r)=C_1r\exp\left[-\frac{r^2}{2(\sigma_1^2+\sigma_2^2)}
+
\frac{T_2}{\sigma_2^2}\int_0^r\left(\hat{\mathbf f}_{21}(s)\cdot\mathbf e\right)f_{21}(s)\,ds\right]I_0\left(\frac{R_\lambda r}{\sigma_1^2+\sigma_2^2}\right),
\label{pr_reci}
\end{equation}

\noindent where \(C_1\) is the normalization constant, distinct from $C$ in Eq.\,\eqref{prey stationary}. 

Alternatively, an analytical solution can be obtained when the two individuals have the same home-range crossing time, $T_1=T_2=T$, without requiring equal response strengths or opposite response directions. In this case,

\begin{equation}
p(r)
=
C_rr
\exp\left[
-\frac{r^2}{
2\left(\sigma_1^2+\sigma_2^2\right)
}
+
\frac{T}{
\sigma_1^2+\sigma_2^2
}
\int_0^r
F(s)\,ds
\right]
I_0\left(
\frac{R_\lambda r}{
\sigma_1^2+\sigma_2^2
}
\right),
\label{pr relative maintext}
\end{equation}

\noindent where

\begin{equation}
F(r)
=
\left(\hat{\mathbf f}_{21}(r)
\cdot\mathbf e\right)f_{21}(r)
-
\left(\hat{\mathbf f}_{12}(r)
\cdot\mathbf e\right)f_{12}(r),
\end{equation}

\noindent and $C_r$ is the normalization constant.

These analytically solvable cases are particularly relevant to movement responses between conspecific individuals, which may exhibit similar movement characteristics and mutual behavioral responses. Specifically, equal home-range crossing times represent similar tendencies to return to their respective home-range centers, while the condition $T_1/\sigma_1^2=T_2/\sigma_2^2$ corresponds to equal diffusion coefficients. Also, reciprocal movement responses may provide a reasonable approximation for movement responses between individuals of the same species. Under these conditions, attractive movement responses can represent mate seeking, aggregation, or other underlying mechanisms, whereas repulsive movement responses can represent competition or avoidance behavior between individuals.

In terms of the resulting encounter statistics, these reciprocal bidirectional cases exhibit qualitatively similar behavior to the sessile-target case discussed in the previous section. This similarity arises because the movement responses alter the relative separation of the two individuals in the same qualitative manner, drawing them closer under attraction and maintaining larger separations under repulsion. We therefore do not repeat the detailed parameter-by-parameter analysis here. Nevertheless, this formulation extends the framework to situations in which both individuals are mobile, providing a useful basis for studying a broader class of encounter processes.

\subsubsection{Unidirectional movement responses}

Apart from the special cases discussed in the previous sections, an analytical expression for the stationary distance distribution $p(r)$ is typically unavailable. In these scenarios, we use direct simulations of the individual-based stochastic dynamics to estimate the stationary distribution and encounter statistics. To reduce the number of free parameters, we consider a unidirectional movement response in which individual 1 follows pure Ornstein-Uhlenbeck motion, while individual 2 experiences an attractive or repulsive movement response due to the presence of individual 1. The dynamics are described by

\begin{align}
d\mathbf{X}_1(t) &= -\frac{1}{T_1}\,\mathbf{X}_1(t)\,dt + \sqrt{\frac{2{\sigma_{1}}^2}{T_1}}\,d\mathbf{W}_1(t), \label{eq:uni base1}\\
d\mathbf{X}_2(t) &= -\frac{1}{T_2}\,(\mathbf{X}_2(t) - \bm{R_\lambda})\,dt +(\hat{\mathbf{f}}_{21}(r) \cdot \mathbf{e}) f_{21}(r)\mathbf{e}\,dt + \sqrt{\frac{2{\sigma_{2}}^2}{T_2}}\,d\mathbf{W}_2(t). \label{eq:uni base2}
\end{align}

\begin{figure}
    \centering
    \includegraphics[width=0.6\textwidth]{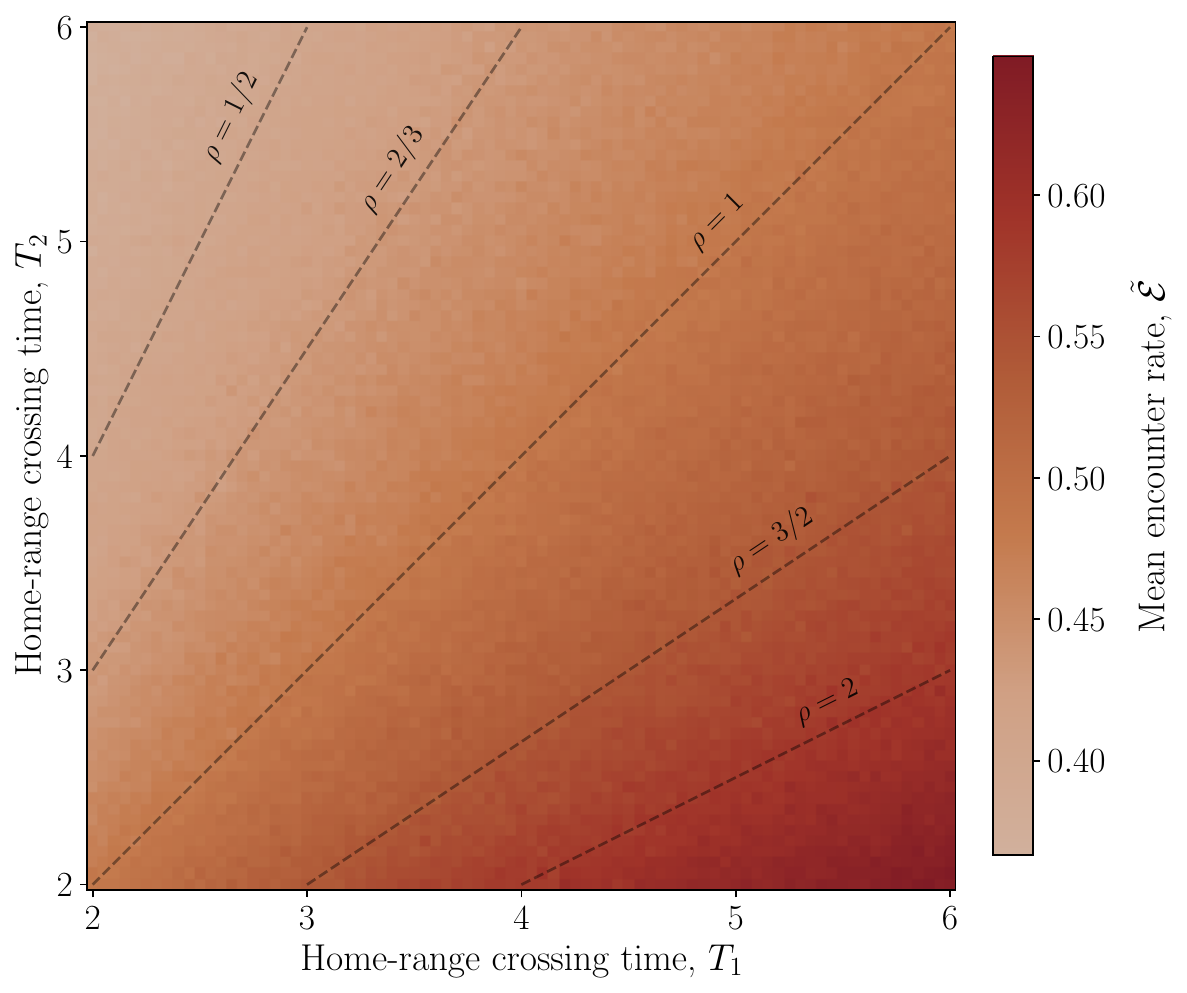}
    \caption{Heatmap of the mean encounter rate $\tilde{\mathcal{E}}$ as a function of $T_1$ and $T_2$ for an attractive movement response with $\kappa=15$. The dashed lines indicate constant values of the ratio $\rho=T_1/T_2$, corresponding to $\rho=1/2$, $2/3$, $1$, $3/2$, and $2$. The remaining parameters are fixed at $\sigma_1=\sigma_2=0.5$, $R_\lambda=0.3$, $l=1$, $l_0=0.1$, $\gamma=1$ and $q=0.1$. The simulations were run for $100$ time units across $1$ million independent realizations, with initial conditions sampled from the stationary OU distribution of both individuals.}
    \label{fig:encounter uni heatmap}
\end{figure}

\noindent As discussed previously, movement responses produce qualitatively similar effects on the stationary distance distribution across different scenarios. However, without an analytical expression for $p(r)$, it remains unclear whether the dependence on the home-range crossing times $T_i$ cancels out in the stationary distribution and hence in the mean encounter rate. To investigate this, we vary the home-range crossing time $T$ for both individuals while keeping all other parameters fixed, and examine their effects on the mean encounter rate through individual-based simulations (Fig.~\ref{fig:encounter uni heatmap}). We present heatmaps only for attractive movement responses, as repulsive movement responses lead to very low encounter probabilities and would require more realizations of the encounter process to reduce statistical noise. The attractive case is sufficient to demonstrate the key features of the dependence of encounter rates on the movement parameters.

The heatmap in Fig.\,\ref{fig:encounter uni heatmap} shows the effects of the home-range crossing times $T_1$ and $T_2$ on the mean encounter rate. Although the movement of individual 1 is unaffected by individual 2 and its stationary utilization distribution depends only on $\sigma_1$, its dynamics influence the relative motion between the two individuals and hence their mean encounter rate. Increasing $T_1$ enhances the mean encounter rate, as it slows the movement of individual 1 by reducing both the strength of its home-restoring drift and its diffusion coefficient. This allows individual 2 to follow individual 1 more effectively. On the other hand, increasing $T_2$ reduces the mean encounter rate, as individual 2 responds more slowly to the movement of individual 1, making it less effective at maintaining proximity.

With our choice of movement response function, both the home-restoring and movement responses, as well as the diffusion coefficient, scale as $1/T$. Thus, varying $T$ does not alter the relative strengths of these components, but changes the individual's overall characteristic timescale. As can be seen from Eqs.\,\eqref{J1} and \eqref{J2}, a common factor of $1/T_i$ can be extracted from each probability current $\mathbf{J}_i$. Under the stationary condition ($\partial P/\partial t=0$), the dependence of the inter-individual separation distribution $p(r)$ on $T_1$ and $T_2$ enters only through their ratio $\rho=T_1/T_2$. The same therefore holds for the mean encounter rate. This explains the gradual variation in the mean encounter rate from the lower-right to the upper-left region of the heatmap. To illustrate this dependence, we overlay dashed lines corresponding to different fixed values of $\rho$, along each of which the mean encounter rate is theoretically constant. This demonstrates that it is the relative, rather than the absolute, timescales of individual movement that govern the mean encounter rate.

\section{Discussion}

In this study, we extended the Ornstein–Uhlenbeck (OU) model of range-resident animal movement to incorporate movement responses between two individuals. Our framework does not impose a specific functional form on these responses, requiring only that they be measurable and bounded, and therefore accommodates a broad range of response mechanisms. We do, however, adopt a specific scaling of the response strength with the typical OU home-restoring drift, $\sigma_i/T_i$, thus defining a dimensionless measure of response strength, $\kappa$, that facilitates comparisons across different taxa. Combining analytical calculations with individual-based simulations, we investigated how these movement responses affect the stationary pairwise distance distribution and the resulting mean encounter rate. We obtained analytical solutions for several special cases, including response to the presence of a sessile target (another individual or a landscape feature), attraction/repulsion between individuals with equal home-range crossing times, and reciprocal movement responses between individuals with equal diffusion coefficients ($\sigma_1^2/T_1=\sigma_2^2/T_2$). We also derived a small-encounter-range approximation for the mean encounter rate and used numerical simulations to investigate more general scenarios.

Our results show that attractive responses increase the probability of small pairwise distances, producing a peak in the stationary distance distribution near $r=0$ and thereby enhancing encounters. Repulsive responses have the opposite effect. However, the magnitude of these effects depends on the underlying movement characteristics and the spatial configuration of home-range centers. Beyond these general trends, our framework identifies three notable features of encounter rates for range-resident animals with inter-dependent movements.

First, when the home-range centers are sufficiently close, pairwise attraction can produce a plateau in the encounter rate over a range of home-range sizes (Fig.~\ref{fig:encounter sessile 3} (b)). In this regime, attraction keeps most of the probability mass within the encounter range $q$, even as the home-range size increases. The encounter rate begins to decrease only when the home range becomes sufficiently large for the individuals to move beyond the response range.

Second, attractive responses can give rise to bimodal pairwise-distance distributions, whether the movement responses involve a sessile target or another moving individual. This contrasts with the classical OU model, which can produce only unimodal distributions, and provides a potential explanation for the multimodal utilization distributions and inter-individual spacing distributions observed in animals \citep{
kasahara2020rice,moskat2019bimodal,young2025gps,brand2025ecological,kononowicz2025spatio,terada2024bimodal}. Our work thus provides an improved framework that illustrates how much short-range movement responses can impact not only encounter rates, but also long-term patterns of space use in ways that independent OU models cannot capture.

Finally, movement responses make the mean encounter rate depend on the temporal characteristics of movement (Fig.~\ref{fig:encounter uni heatmap}). For OU motion, the stationary spatial distribution is uniquely determined by $\sigma$ and is independent of the home-range crossing time $T$. With the addition of movement responses, the mean encounter rate depends on the relative movement timescales of the two individuals even when $\sigma$ is fixed. This demonstrates that the stationary arrangement of individual utilization distributions alone is insufficient to characterize their mean encounter rates when the individuals respond to one another, and this effect must therefore be appropriately accounted for when developing estimators for encounter statistics \citep{noonan2021estimating}.

Our results suggest the dependence of the encounter rate on movement responses and on the relative pace of individuals should change population dynamics beyond the effects of range residency alone \citep{menezes2025range}. Studying these consequences requires two extensions of the pairwise model. The first includes more than two individuals. One individual may respond to many others, or all individuals may respond to each other. These settings would show how the encounter rate depends on where home-range centers are located, for example on how clustered or densely packed they are. The second extension adds the interactions that follow encounters, such as predation, mating or disease transmission, and their demographic outcomes \citep{vargas2025non}. Together, these extensions would provide an important bridge between movement ecology, collective behavior, and ecological interactions, linking individual movement rules to population-level dynamics.

Although animal movement provides the primary motivation for this study, the interplay between attraction to preferred states and responses to other agents extends well beyond ecological systems. Pedestrians may be attracted to shop window displays or street performances while avoiding other pedestrians \citep{kwak2013collective}. Street gangs return to their home territories and avoid the activity centers of rival gangs \citep{hegemann2011geographical}. Similar dynamics also shape social encounters in mobile communication networks \citep{boldrini2010hcmm} and disease transmission through human movement \citep{belik2011natural}. Moreover, the preferred states need not be physical. Individuals hold on to prior opinions while being drawn toward or pushed away from the opinions of others \citep{nordio2017belief,nordio2019opinion}. Financial institutions return to intrinsic stable risk levels while being drawn toward the average risk of the system \citep{garnier2013large}.  Extending our framework to these systems could make models with explicit responses between agents more analytically tractable, and also provide a unified foundation for understanding how individual preferences and inter-agent responses shape encounters across ecological, social, and economic systems.

\section*{Acknowledgements}
This work was partially funded by the Center for Advanced Systems Understanding (CASUS), which is financed by Germany’s Federal Ministry of Research, Technology and Space (BMFTR) and by the Saxon Ministry for Science, Culture and Tourism (SMWK) with tax funds on the basis of the budget approved by the Saxon State Parliament. The São Paulo Research Foundation (FAPESP) provided additional support through grants ICTP-SAIFR 2021/14335-0 (RMG and RM) and \#2024/18255-0 (RM).

\bibliography{reflistV2}

\newpage

\section*{Appendices}
\begin{appendices}

\section{Proof of Ergodicity}
\label{proof ergodic}

In this section, we demonstrate that the four-dimensional system described by Eqs.\,\eqref{eq:base1} and \eqref{eq:base2} is ergodic. The theoretical basis of this proof follows from \citep{meyn1993stability,meyn1993stability3}, and a similar approach has been employed to prove ergodicity in a one-dimensional model of opinion dynamics \citep{nordio2017belief}. We will derive several preliminary conditions before obtaining our final result.

First, we find the extended generator $\mathcal{A}$ of our stochastic system, which has four variables: $x_1$, $y_1$, $x_2$, and $y_2$. We can write the set of stochastic differential equations in matrix form as

\begin{align}
dX(t) = u(X(t))\,dt + G\,dW(t),
\label{general}
\end{align}

\noindent where

\begin{align}
X(t)
&=
\begin{pmatrix}
x_1(t) \\
y_1(t) \\
x_2(t) \\
y_2(t)
\end{pmatrix},
&
dW(t)
&=
\begin{pmatrix}
dW_{1x}(t) \\
dW_{1y}(t) \\
dW_{2x}(t) \\
dW_{2y}(t)
\end{pmatrix},
&
G
&=
\operatorname{diag}\left(\sqrt{\frac{2\sigma_1^2}{T_1}},\sqrt{\frac{2\sigma_1^2}{T_1}},\sqrt{\frac{2\sigma_2^2}{T_2}},\sqrt{\frac{2\sigma_2^2}{T_2}}\right),
\label{diffusion appendix}
\end{align}

\noindent and the drift vector is

\begin{align}
u(X(t))
=
\begin{pmatrix}
-\frac{x_1}{T_1}
+ (\hat{\mathbf{f}}_{12}(r) \cdot \mathbf{e})f_{12}(r)\frac{x_2-x_1}{r}
\\[4pt]
-\frac{y_1}{T_1}
+(\hat{\mathbf{f}}_{12}(r) \cdot \mathbf{e}) f_{12}(r)\frac{y_2-y_1}{r}
\\[4pt]
-\frac{x_2-\lambda_x}{T_2}
+ (\hat{\mathbf{f}}_{21}(r) \cdot \mathbf{e})f_{21}(r)\frac{x_2-x_1}{r}
\\[4pt]
-\frac{y_2-\lambda_y}{T_2}
+ (\hat{\mathbf{f}}_{21}(r) \cdot \mathbf{e})f_{21}(r)\frac{y_2-y_1}{r}
\end{pmatrix},
\end{align}
where $\bm{R_\lambda} = (\lambda_x, \lambda_y)$.

According to the Ito formula, a function $Y(X(t),t)$ that is twice continuously differentiable in space and once continuously differentiable in time satisfies

\begin{align}
dY(X(t),t)
=&
\left[
\frac{\partial Y(X(t),t)}{\partial t}
+ \nabla Y(X(t),t)\cdot u
+ \frac{1}{2}
\operatorname{Tr}
\left(
GG^{\mathrm T}\nabla^2 Y(X(t),t)
\right)
\right]dt
\nonumber\\
&\quad
+ \left[\nabla Y(X(t),t)\right]^{\mathrm T}G\,dW(t).
\end{align}

Therefore, the extended generator for our system $\mathcal{A}$ is defined as 

\begin{equation}
    \mathcal{A} Y(X(t),t)
    = \frac{\partial Y(X(t),t)}{\partial t} + \nabla Y(X(t),t) \cdot u
    + \tfrac{1}{2} \operatorname{Tr}\!\big( GG^{\mathrm{T}} \nabla^{2} Y(X(t),t) \big).
\end{equation}

\subsection{Proof of positive recurrence condition}
\label{B1}

Positive Harris recurrence means that every set with positive \(\varphi\)-measure is eventually hit with probability one from any initial state, and that the associated invariant measure is finite and can be normalized to be a probability measure. To prove that our system is positive Harris recurrent, we first verify the positive recurrence condition (CD2) in \citep{meyn1993stability3}. This condition requires the existence of constants $c',d' > 0$, a measurable set $C$ and functions $f(x) \geq 1$ and $g(x) \geq 0$ such that

\begin{equation}
     \mathcal{A}g(x) \leq -c'f(x) + d'\mathbf{1}_{C}(x),
     \label{recurrencecondition}
\end{equation}

\noindent where $\mathbf{1}_{C}(x)$ is the indicator function that equals 1 when $x \in C$ and 0 otherwise. In our proof, we choose $f(x)$ and $g(x)$ both to equal a norm-like function $V(X(t)) = |\mathbf{X}_1(t)|^2 + |\mathbf{X}_2(t)|^2 + 1$. The reason we add a $+1$ is to satisfy the requirement that $f(x) \geq 1$. We now write $(\mathcal{A}+c')V(X(t))$ explicitly as

\begin{equation}
\begin{aligned}
(\mathcal{A}+c')V(X(t))
={}&
\left(c'-\frac{2}{T_1}\right)|\mathbf{X}_1(t)|^2
+
\left(c'-\frac{2}{T_2}\right)|\mathbf{X}_2(t)|^2
+
\frac{2}{T_2}\mathbf{X}_2(t)\cdot\boldsymbol{R_\lambda}
\\
\quad
&+
2(\hat{\mathbf{f}}_{12}(r) \cdot \mathbf{e})f_{12}(r)\mathbf{X}_1(t)\cdot \mathbf{e}
+
2(\hat{\mathbf{f}}_{21}(r) \cdot \mathbf{e})f_{21}(r)\mathbf{X}_2(t)\cdot \mathbf{e}\\
&+
2\left(\frac{2\sigma_1^2}{T_1}+\frac{2\sigma_2^2}{T_2}+\frac{c'}{2}\right).
\end{aligned}
\label{generator2}
\end{equation}

Because the response strength $f_{ij}(r)$ is bounded, and since $|\hat{\mathbf f}_{ij}(r)\cdot\mathbf e|\le 1$ and $|\mathbf X_i(t)\cdot\mathbf e|\le |\mathbf X_i(t)|$, we define $m$ to be the common upper bound of $f_{12}(r)$ and $f_{21}(r)$ and use the elementary inequality to write

\begin{equation}
    2(\hat{\mathbf{f}}_{ij}(r) \cdot \mathbf{e})f_{ij}(r)\mathbf{X}_i(t)\cdot \mathbf{e} \leq \eta_1 | \mathbf{X}_i(t) |^2  + \frac{m^2}{\eta_1},
    \label{extend5}
\end{equation}

\noindent and 

\begin{equation}
    \frac{2}{T_2} \mathbf{X}_2(t) \cdot \boldsymbol{R_\lambda} \leq \frac{1}{T_2} (\eta_2|\mathbf{X}_2(t)|^2 + \frac{|\boldsymbol{R_\lambda}|^2}{\eta_2}),
    \label{extend4}
\end{equation}

\noindent where $\eta_1$ and $\eta_2$ are two arbitrary positive constants.

Substituting Eqs.\,\eqref{extend4} and \eqref{extend5} into Eq.\,\eqref{generator2}, we obtain

\begin{equation}
\begin{aligned}
(\mathcal{A}+c')V(X(t))
\leq{}&
\left(c'-\frac{2}{T_1} + \eta_1 \right)|\mathbf{X}_1(t)|^2
+
\left(c'-\frac{2}{T_2} + \eta_1 + \frac{\eta_2}{T_2}\right)|\mathbf{X}_2(t)|^2\\
+&2\left(\frac{2\sigma_1^2}{T_1}+\frac{2\sigma_2^2}{T_2}+\frac{c'}{2}\right) + \frac{|\bm{R_\lambda}|^2}{T_2\eta_2} + \frac{2m^2}{\eta_1}.
\end{aligned}
\label{generator3}
\end{equation}

We can choose $c'$, $\eta_1$ and $\eta_2$ small enough to ensure the coefficients of the first two terms are both negative. As a result, we can choose the set $C$ to be large such that when our system is outside the set $C$, $|X_1(t)|^2 + |X_2(t)|^2$ is large enough so the RHS of Eq.\,\eqref{generator3} remains negative. Moreover, within the set $C$, the value of the RHS of Eq.\,\eqref{generator3} is finite, and we can choose $d'$ to be larger than the maximum possible value of the RHS of Eq.\,\eqref{generator3} and the recurrence condition Eq.\,\eqref{recurrencecondition} is thus proved. Notice that because our $V(X(t))$ is norm-like, we have also proved that our process is non-explosive.

\subsection{Verifying petite sets for the transition probabilities of the system}
\label{B2}

In this step, we prove that, for our stochastic system, every non-empty compact set 
\(C\subset\mathbb{R}^n\) is petite for the transition kernel \(P^t\). Let 
\({X}=\mathbb{R}^n\) denote the state space. A set \(C\in\mathcal{B}(X)\) 
is called petite if there exist a probability measure \(a\) on the time domain and a 
nontrivial measure \(\nu\) on $X$ such that

\begin{equation}
    K_a(x,A)
    =
    \int_0^{\infty} P^t(x,A)\,a(dt)
    \geq \nu(A),
    \qquad
    \forall x\in C,\ \forall A\in\mathcal{B}(X).
    \label{definition}
\end{equation}

Here, each $x$ represents a possible state of the stochastic system. $\mathcal{B}(X)$ denotes the Borel $\sigma$-algebra on the state space $X$. The term $P^t(x, A)$ denotes the transition probability of the Markov process, giving the probability that the process starting from state $x$ at time $0$ will be found in the measurable set $A$ after time $t$. The integral in Eq.\,\eqref{definition} averages the transition probabilities $P^t(x,A)$ over different times $t$ according to the probability measure $a$. It indicates that, starting from any point in $C$ and after a suitably randomized time, all processes have a non-zero probability of entering a common non-zero measurable set.

For the full two-individual system, the diffusion matrix is constant and non-degenerate provided that $2\sigma_1^2/T_1>0$ and $2\sigma_2^2/T_2>0$, so the noise acts in all directions of the state space. In the sessile-target case, although $\sigma_1=0$ and hence $2\sigma_1^2/T_1=0$, $\mathbf X_1$ is fixed and is therefore no longer a dynamical variable of the system. The state space then reduces from $\mathbb R^4$ to $\mathbb R^2$, and the diffusion matrix in Eq.\,\eqref{diffusion appendix} reduces to a $2\times2$ matrix, which remains non-degenerate provided that $2\sigma_2^2/T_2>0$.

From Theorem 1.2 of \citep{menozzi2021density}, the transition probability $P^t(x,A)$ admits a continuous density $p_t(x,y)$ that satisfies a Gaussian lower bound. Therefore, for any fixed time $t_0>0$ and a compact set $B\subset\mathbb{R}^n$ with positive Lebesgue measure, there exists a constant $\varepsilon>0$ such that

\begin{equation}
    p_{t_0}(x,y)\geq \varepsilon,
\qquad
\forall x\in C,\ \forall y\in B.
\end{equation}

We can further develop this result to write

\begin{equation}
    P^{t_0}(x,A)
  = \int_{A} p_{t_0}(x,y)\,dy
  \ \ge\ \int_{A\cap B} p_{t_0}(x,y)\,dy
  \ \ge\ \int_{A\cap B} \varepsilon\,dy
  \ =\ \varepsilon\,\operatorname{Leb}(A\cap B).
  \label{condition2}
\end{equation}

Thus, we choose $a$ to be a delta distribution peak on $t_0$ and the nontrivial finite measure $\nu$ as 

\begin{equation}
    \nu(\cdot) = \varepsilon\,\operatorname{Leb}\big(\cdot \cap B\big).
\end{equation}

Since \(B\) is bounded and has positive Lebesgue measure, \(\nu\) is a nontrivial 
finite measure. With this choice,
\begin{equation}
    K_a(x,A)
    =
    \int_0^\infty P^t(x,A)\,a(dt)
    =
    P^{t_0}(x,A)
    \geq
    \nu(A),
    \qquad
    \forall x\in C,\ \forall A\in\mathcal{B}(X).
    \label{appendix final condition}
\end{equation}

Hence, every non-empty compact set \(C\subset\mathbb{R}^n\) is petite for the 
transition kernel \(P^t\) of our system.

\subsection{Completion of the proof}

We can choose the set $C$ in Section~\ref{B1} to be compact, and hence closed. Because $V(X(t))$ is continuous, it is bounded on $C$. Moreover, from the results of Section~\ref{B2}, every compact set is petite. Given the fact that our system defines a non-explosive right process and satisfies the positive recurrence condition established in Section~\ref{B1}, Theorem~4.2 of \citep{meyn1993stability3} implies that our system is positive Harris recurrent and admits a unique stationary distribution. 

Furthermore, since the lower bound in Eq.\,\eqref{appendix final condition} holds for any fixed $t_0>0$, every compact set is also petite for the corresponding $t_0$-skeleton chain. Therefore, by Theorem~5.1 of \citep{meyn1993stability3}, the process is ergodic.

\label{appendix B}

\section{Derivation of the analytical solutions in special cases}\label{appendix A}

In this Appendix, we discuss the conditions under which the stationary distribution of the inter-individual distance, $p(r)$, can be obtained analytically. We first derive the stationary solution under the detailed-balance condition, which provides a direct route to the full stationary state of the system. We then show that, when only the relative dynamics are considered, an analytical expression for $p(r)$ can be obtained under different conditions.

\subsection{Analytical solution under detailed balance}

The joint probability density $P(\mathbf{X}_1,\mathbf{X}_2,t)$ of the process defined by Eqs.\,\eqref{eq:base1} and \eqref{eq:base2} obeys the continuity equation

\begin{equation}
\frac{\partial P}{\partial t}=-\nabla_1\cdot \mathbf{J}_1-\nabla_2\cdot\mathbf{J}_2 ,
\label{eq:A-continuity}
\end{equation}

\noindent where $\nabla_i=\partial/\partial\mathbf{X}_i$ and the probability currents are

\begin{align}
\mathbf{J}_1 &= \left[-\frac{\mathbf{X}_1}{T_1}+(\hat{\mathbf{f}}_{12}(r) \cdot \mathbf{e})f_{12}(r)\mathbf{e}\right]P-\frac{\sigma_1^2}{T_1}\nabla_1 P, \label{J1}\\
\mathbf{J}_2 &= \left[-\frac{\mathbf{X}_2-\boldsymbol{R_\lambda}}{T_2}+(\hat{\mathbf{f}}_{21}(r) \cdot \mathbf{e})f_{21}(r)\mathbf{e}\right]P-\frac{\sigma_2^2}{T_2}\nabla_2 P. \label{J2}
\end{align}

Here, $\mathbf{e}$ and $\hat{\mathbf{f}}_{ij}(r)$ are defined as in Subsection~\ref{Accounting for non-independent movement}, with $\hat{\mathbf{f}}_{ij}(r)=\pm\mathbf{e}$ depending on whether the movement response acts parallel or antiparallel to the radial direction. The diffusion coefficient of individual $i$ is $D_i=\sigma_i^2/T_i$, which
follows from the noise amplitude $\sqrt{2\sigma_i^2/T_i}$ in Eqs.\,\eqref{eq:base1} and \eqref{eq:base2}. 

A stationary density satisfies $\nabla_1\cdot\mathbf{J}_1+\nabla_2\cdot\mathbf{J}_2=0$. This single scalar condition has no closed-form solution for a general response function, because the drift depends nonlinearly on $r$ and couples the two positions. We therefore look for solutions of the stronger condition

\begin{equation}
\mathbf{J}_1=\mathbf{J}_2=\boldsymbol{0},
\label{eq:A-db}
\end{equation}

\noindent which states that the stationary state carries no probability current and hence satisfies detailed balance. Whenever a normalizable $P$ obeying \eqref{eq:A-db} exists, that $P$ is stationary by construction, and it is the unique stationary density because the process is ergodic (Appendix\,\ref{proof ergodic}).

\subsubsection{Conditions for an analytical solution of \texorpdfstring{$P$}{P}}

We first determine the conditions under which such a $P$ exists. Setting Eqs.\,\eqref{J1} and \eqref{J2} to 0 and dividing both sides by $P$, using $\nabla_i P/P=\nabla_i \ln P$ and multiplying by $T_i/\sigma_i^2$, we obtain

\begin{align}
\nabla_1 \ln P
&=
-\frac{\mathbf{X}_1}{\sigma_1^2}
+
(\hat{\mathbf{f}}_{12}(r) \cdot \mathbf{e})\frac{T_1}{\sigma_1^2}f_{12}(r)\mathbf{e}, \label{grad1}\\
\nabla_2 \ln P &= -\frac{\mathbf{X}_2-\boldsymbol{R_\lambda}}{\sigma_2^2} + (\hat{\mathbf{f}}_{21}(r) \cdot \mathbf{e})\frac{T_2}{\sigma_2^2}f_{21}(r)\mathbf{e}. \label{grad2}
\end{align}

The structure of Eqs.\,\eqref{grad1} and \eqref{grad2} naturally separates the contributions of range residency and movement responses. The first term in each equation can be integrated directly, yielding the contributions $-|\mathbf X_1|^2/(2\sigma_1^2)$ and $-|\mathbf X_2-\boldsymbol{R_\lambda}|^2/(2\sigma_2^2)$, respectively. The remaining terms arise from the movement response and depend only on the inter-individual distance $r$. We therefore ask whether these movement response contributions can be generated by a common scalar function $U(r)$. If such a function exists, the stationary distribution can be written in a Boltzmann-like form, for which we use the ansatz

\begin{equation}
\ln P
=
-\frac{|\mathbf{X}_1|^2}{2\sigma_1^2}
-\frac{|\mathbf{X}_2-\boldsymbol{R_\lambda}|^2}{2\sigma_2^2}
+U(r) + \mathrm{const},
\label{ansatz}
\end{equation}

\noindent implying that the stationary distribution is the product of the two independent Ornstein--Uhlenbeck Gaussians and a Boltzmann-like weight $e^{U(r)}$ that carries all the effect of the movement responses. To substitute Eq.\,\eqref{ansatz} into Eqs.\,\eqref{grad1} and \eqref{grad2}, we first need to compute the gradients of the inter-individual distance. Because $\mathbf{e}=(\mathbf{X}_2-\mathbf{X}_1)/r$ for $r>0$, differentiating $r=|\mathbf{X}_2-\mathbf{X}_1|$ with respect to each position gives

\begin{equation}
\nabla_1 r = -\mathbf{e}, \qquad \nabla_2 r = +\mathbf{e},
\label{gradr}
\end{equation}

\noindent which reflects that $r$ does not change when both individuals are translated together. Using \eqref{gradr} and the chain rule $\nabla_i U(r)=U'(r)\nabla_i r$ to substitute the ansatz into Eqs.\,\eqref{grad1} and \eqref{grad2} gives

\begin{eqnarray}
    \nabla_1 \ln P &=& -\frac{\mathbf{X}_1}{\sigma_1^2} - U'(r)\mathbf{e}, \label{p1}\\ 
    \nabla_2 \ln P &=& -\frac{\mathbf{X}_2-\boldsymbol{R_\lambda}}{\sigma_2^2} + U'(r)\mathbf{e}.\label{p2}
\end{eqnarray}

Matching these against Eqs.\,\eqref{grad1} and \eqref{grad2} imposes that the potential must simultaneously satisfy 

\begin{align}
-U'(r)
&=
(\hat{\mathbf{f}}_{12}(r) \cdot \mathbf{e})\frac{T_1}{\sigma_1^2}f_{12}(r), \label{U1}
\\
U'(r)
&=
(\hat{\mathbf{f}}_{21}(r) \cdot \mathbf{e})\frac{T_2}{\sigma_2^2}f_{21}(r). \label{U2}
\end{align}

Therefore, the general Fokker-Planck equation \eqref{eq:A-continuity} with probability currents \eqref{J1} and \eqref{J2} admits stationary solutions of the form 

\begin{equation}
P(\mathbf{X}_1,\mathbf{X}_2)
=
\frac{1}{Z}
\exp\left[
-\frac{|\mathbf{X}_1|^2}{2\sigma_1^2}
-\frac{|\mathbf{X}_2-\boldsymbol{R_\lambda}|^2}{2\sigma_2^2}
+U(r)
\right],
\label{px1x2 normal}
\end{equation}

\noindent with $Z$ being a normalization constant. Although the above derivation assumes $r>0$, the stationary density extends continuously to $r=0$ because $U(r)$ has a finite limit as $r\to0$. Then, to obtain the distribution of the inter-individual distance \(r\) from the joint distribution \(P(\mathbf{X}_1,\mathbf{X}_2)\), we integrate $P(\mathbf{X}_1,\mathbf{X}_2)$ over all configurations constrained to a fixed separation \(r\):

\begin{align}
p(r)
&=
\int P(\mathbf{X}_1,\mathbf{X}_2)\,
\delta\!\left(r - \left| \mathbf{X}_2 - \mathbf{X}_1 \right|\right)\,
d\mathbf{X}_1\, d\mathbf{X}_2.
\label{px1x2 polar}
\end{align}

\subsubsection{From analytical conditions to the main-text cases}

Having derived the analytical solution under fairly general mathematical conditions, we now ask under what concrete system settings these conditions are satisfied, and how the resulting cases correspond to those considered in the main text.

First, since the same function $U(r)$ must simultaneously satisfy Eqs.\,\eqref{U1} and \eqref{U2}, the simplest case is obtained by fixing one of the individuals, for example by setting $\mathbf{X}_1\equiv \mathbf{0}$. This removes one variable from the system, so that only Eq.\,\eqref{U2} needs to be satisfied. In this reduced system, detailed balance follows automatically. This is precisely the case of a sessile target and a moving searcher considered in the main text.

Alternatively, requiring Eqs.\,\eqref{U1} and \eqref{U2} to hold simultaneously leads to the condition

\begin{equation}
    -(\hat{\mathbf{f}}_{12}(r) \cdot \mathbf{e})\frac{T_1}{\sigma_1^2}f_{12}(r) = (\hat{\mathbf{f}}_{21}(r) \cdot \mathbf{e})\frac{T_2}{\sigma_2^2}f_{21}(r),
\end{equation}

\noindent which must be satisfied for all $r\geq0$. This condition is satisfied for reciprocal bidirectional movement responses when both individuals have the same ratio $T_i / \sigma_i^{2}$ and $f_{12}(r)=f_{21}(r)=f(r)$, provided that the two movement responses act in opposite directions. In both cases, the same expression for $U(r)$ is obtained,

\begin{equation}
U(r) =
\int_{0}^{r}
\left(\hat{\mathbf{f}}_{21}(s)\cdot\mathbf{e}\right)
\frac{T_2}{\sigma_2^2}
f_{21}(s)\,ds.
\end{equation}

Substituting this expression for $U(r)$ into Eq.\,\eqref{px1x2 normal}, and then transforming the joint distribution according to Eq.\,\eqref{px1x2 polar}, yields the corresponding stationary distribution of the inter-individual distance.

For \textit{a moving searcher and a sessile target}, the stationary distance distribution is

\begin{align}
p(r)
&= C\, r\,
\exp\!\left[
-\frac{r^2}{2\sigma_2^2}
+ 
\frac{T_2}{\sigma_2^2}\int_0^r (\hat{\mathbf{f}}_{21}(s) \cdot \mathbf{e})f_{21}(s)\,ds
\right]
I_0\!\left(
\frac{R_\lambda r}{\sigma_2^2}
\right),
\label{prey stationary append}
\end{align}

\noindent where $C$ is the normalization constant.

For \textit{two moving organisms with equal diffusion coefficients and reciprocal movement responses}, the stationary distance distribution is

\begin{equation}
p(r)=C_1r\exp\left[-\frac{r^2}{2(\sigma_1^2+\sigma_2^2)}
+
\frac{T_2}{\sigma_2^2}\int_0^r\left(\hat{\mathbf f}_{21}(s)\cdot\mathbf e\right)f_{21}(s)\,ds\right]I_0\left(\frac{R_\lambda r}{\sigma_1^2+\sigma_2^2}\right),
\label{pr_reci_appen}
\end{equation}

\noindent where \(C_1\) is the normalization constant different from $C$.

\subsection{Analytical solution from reduced relative dynamics}

The detailed-balance approach provides the full joint stationary distribution, from which both the distance distribution and the individual spatial distributions can be obtained. However, if our primary interest is the inter-individual distance, an alternative analytical route is to consider the relative dynamics directly, which leads to a different set of conditions for obtaining $p(r)$ analytically.

Defining the relative position vector as $\mathbf r=\mathbf X_2-\mathbf X_1$, and subtracting Eq.\,\eqref{eq:base1} from Eq.\,\eqref{eq:base2}, we obtain the stochastic equation governing $\mathbf r$:

\begin{equation}
d\mathbf r
=
\left[
\left(\frac{1}{T_1}-\frac{1}{T_2}\right)\mathbf X_1
-\frac{\mathbf r-\boldsymbol{R_\lambda}}{T_2}
+F(r)\bf e
\right]dt
+
\sqrt{2 D_r}
\,d\mathbf W_r,
\label{dr appendix}
\end{equation}

\noindent where

\begin{equation}
F(r)
=
\left(\hat{\mathbf f}_{21}(r)
\cdot\mathbf e\right)f_{21}(r)
-
\left(\hat{\mathbf f}_{12}(r)
\cdot\mathbf e\right)f_{12}(r),
\qquad
D_r
=
\frac{\sigma_1^2}{T_1}
+
\frac{\sigma_2^2}{T_2},
\end{equation}

\noindent and $\mathbf{W_r}$ is a Wiener process obtained from the normalized linear combination of $\mathbf W_1$ and $\mathbf W_2$.

By inspection, when $\mathbf X_1\equiv\mathbf 0$ or $T_1=T_2=T$, the drift term in Eq.\,\eqref{dr appendix} depends only on the relative coordinate $\mathbf r$ and its magnitude. In these cases, analogously to Eq.\,\eqref{eq:A-continuity}, the dynamics can be described by a closed continuity equation for the probability density as

\begin{equation}
\frac{\partial P}{\partial t}
=
-\nabla_{\mathbf r}\cdot\mathbf J,
\end{equation}

\noindent where

\begin{equation}
\mathbf J
=
\left[
-\frac{\mathbf r-\boldsymbol{R_\lambda}}{T}
+
F(r)\mathbf e
\right]P
-
D_r\nabla_{\mathbf r}P .
\end{equation}

Detailed balance is automatically satisfied in this case. Noting that $\nabla_{\mathbf r} r=\mathbf e$, we can then write the stationary distribution $P(\mathbf r)$ 

\begin{equation}
P(\mathbf r)
\propto
\exp\left[
-\frac{
|\mathbf r-\boldsymbol{R_\lambda}|^2
}{
2T D_r
}
+
\frac{1}{D_r}
\int_0^r
F(s)\,ds
\right].
\end{equation}

Substituting the expression for $P(\mathbf r)$ into 

\begin{equation}
    p(r)=\int_{\mathbb R^2}P(\mathbf r)\,\delta\!\left(r-|\mathbf r|\right)\,d\mathbf r,
\end{equation}

\noindent we obtain the stationary radial probability density $p(r)$ as

\begin{equation}
p(r)
=
C_rr
\exp\left[
-\frac{r^2}{
2\left(\sigma_1^2+\sigma_2^2\right)
}
+
\frac{T}{
\sigma_1^2+\sigma_2^2
}
\int_0^r
F(s)\,ds
\right]
I_0\left(
\frac{R_\lambda r}{
\sigma_1^2+\sigma_2^2
}
\right),
\label{pr relative appendix}
\end{equation}

\noindent where $C_r$ is the normalization constant. 

For a sessile target, $\sigma_1=0$ and $f_{12}(r)=0$, Eq.\,\eqref{pr relative appendix} reduces to Eq.\,\eqref{prey stationary append}. For reciprocal movement responses, $f_{12}(r)=f_{21}(r)=f(r)$ and $\hat{\mathbf f}_{21}(r)\cdot\mathbf e=-\hat{\mathbf f}_{12}(r)\cdot\mathbf e$. If the two individuals also have the same ratio $T_i/\sigma_i^2$, Eq.\,\eqref{pr relative appendix} reduces to Eq.\,\eqref{pr_reci_appen}. Since we require $T_1=T_2$ here, equality of the ratios $T_i/\sigma_i^2$ further implies $\sigma_1=\sigma_2$. This shows that the reduced relative dynamics recovers both analytical cases derived above in Eqs.\,\eqref{prey stationary append} and \eqref{pr_reci_appen} within their overlapping parameter regimes. It should be noted, however, that the conditions required by the reduced formulation are different from those of the full detailed-balance approach. In particular, compared with Eq.\,\eqref{pr_reci_appen}, the reduced formulation does not require equal diffusion coefficients or reciprocal movement responses, but requires the same home-range crossing time $T_1=T_2$. Therefore, neither formulation is uniformly less restrictive, and the appropriate approach depends on the parameter regime and the specific application.

This formulation retains only the statistics of the relative separation and loses information about the single-particle spatial distributions, which is preserved in the full detailed-balance solution for the joint distribution. Although the present study focuses exclusively on $p(r)$, for completeness we include the full set of results, which may be useful for future studies.

\section{Mean encounter rate in the small-\texorpdfstring{$q$}{q} limit for the analytical solutions}
\label{appendix C}

In this section, we derive the small-$q$ asymptotic form of the mean encounter rate $\tilde{\mathcal{E}}$ for the analytical solutions obtained in Appendix~\ref{appendix A}, using the top-hat encounter kernel $\Phi(r)$ defined in Eq.\,\eqref{encounter kernel} and the specific response function $f_{ij}(r)$ given in Eq.\,\eqref{f(r) reci}.

Evaluating the integral of $f(s)$ allows Eqs.\,\eqref{prey stationary append}, \eqref{pr_reci_appen} and \eqref{pr relative appendix} to be written in the unified form

\begin{align}
p(r)
=
Z\,r\,
\exp\!\left[
\alpha r^2
-\beta e^{-r/l}
\right]
I_0\!\left(\eta r\right),
\qquad r<l_0,
\label{united pr}
\end{align}

\noindent where $Z$ is determined by normalization over the full range $r\ge0$. Since we assume that encounters occur over short distances, with $q<l_0$, only the form of $p(r)$ for $r<l_0$ is required to calculate the mean encounter rate.

For the specific response function considered in Eq.\,\eqref{f(r) reci}, the dependence on $T$ cancels, allowing the coefficients in Eq.\,\eqref{united pr} to be expressed in the unified form

\begin{equation}
\alpha
=
-\frac{1}{2(\sigma_1^2+\sigma_2^2)},
\qquad
\eta
=
\frac{R_\lambda}{\sigma_1^2+\sigma_2^2},
\end{equation}

\noindent and

\begin{equation}
    \beta = 
\left(\hat{\mathbf f}_{21}(r)
\cdot\mathbf e\right)\frac{\sigma_2 \kappa l}{\sigma_1^2 + \sigma_2^2}
-
\left(\hat{\mathbf f}_{12}(r)
\cdot\mathbf e\right)\frac{\sigma_1 \kappa l}{\sigma_1^2 + \sigma_2^2}.
\end{equation}

The corresponding normalization constants are $Z=Ce^\beta$ for Eq.\,\eqref{prey stationary append}, $Z=C_1e^\beta$ for Eq.\,\eqref{pr_reci_appen}, and $Z=C_{\mathrm{r}}e^\beta$ for Eq.\,\eqref{pr relative appendix}. Setting $\sigma_1=0$ recovers the sessile-target result in Eq.\,\eqref{prey stationary append}, whereas imposing $\hat{\mathbf f}_{21}(r)\cdot\mathbf e=-\hat{\mathbf f}_{12}(r)\cdot\mathbf e$ and $\sigma_1 = \sigma_2$ recovers the reciprocal form in Eq.\,\eqref{pr_reci_appen}.

For $0\le r\le q$, we first require $q/l\ll1$, so that $e^{-r/l}$ can be expanded about $r=0$. This gives

\begin{equation}
\beta e^{-r/l}
=
\beta-\beta\frac{r}{l}
+O\left(\frac{r^2}{l^2}\right).
\end{equation}

The leading $r$-dependent contribution from the movement response term is therefore $\beta r/l$. We define the dimensionless quantity $\delta(r)=\beta r/l$. If $|\delta(q)|\ll1$, then $|\delta(r)|\ll1$ throughout the encounter region, allowing $\exp[-\beta e^{-r/l}]$ to be expanded as

\begin{equation}
\exp\!\left[-\beta e^{-r/l}\right]
=
e^{-\beta}
\left[
1+\delta(r)
+O\!\left(r^2\right)
\right].
\label{interaction expansion}
\end{equation}

Next, we expand the Gaussian factor $\exp(\alpha r^2)$ and the modified Bessel function $I_0(\eta r)$. Requiring $q^2\ll\sigma_1^2+\sigma_2^2$ ensures that $|\alpha|r^2\ll1$ throughout the encounter region, allowing us to write

\begin{equation}
\exp(\alpha r^2)
=
1+\alpha r^2
+
O(\alpha^2 r^4).
\label{alpha expansion}
\end{equation}

Similarly, requiring $q\ll(\sigma_1^2+\sigma_2^2)/R_\lambda$ ensures that $\eta r\ll1$, so that

\begin{equation}
I_0(\eta r)
=
1+\frac{\eta^2r^2}{4}
+
O(\eta^4r^4).
\label{I0 expansion}
\end{equation}

Substituting the expansions in Eqs.\,\eqref{I0 expansion}, \eqref{alpha expansion}, and \eqref{interaction expansion} into Eq.\,\eqref{united pr}, and retaining terms up to second order in $r$, we obtain

\begin{equation}
p(r)
=
Z e^{-\beta}
\left(
r+\frac{\beta}{l}r^2
\right)+O(r^3).
\label{pr small r}
\end{equation}

Following Eq.\,\eqref{mean rate}, we integrate Eq.\,\eqref{pr small r} from $0$ to $q$ to obtain the mean encounter rate as

\begin{align}
\tilde{\mathcal{E}}(q) = \frac{\gamma}{\pi q^2}
\int_0^q p(r)\,dr
&=
\frac{Z \gamma e^{-\beta}}{\pi}
\left(
\frac{1}{2}
+
\frac{\delta(q)}{3}
\right)
+
O(q^2).
\label{q expansion appendix}
\end{align}

To summarize, the validity of Eq.\,\eqref{q expansion appendix} requires all four conditions

\begin{equation}
\frac{q}{l}\ll1,
\qquad
|\delta(q)|\ll1,
\qquad
|\alpha|q^2\ll1,
\qquad
\eta q\ll1,
\end{equation}

\noindent to be satisfied simultaneously. In this study, we use Eq.\,\eqref{q expansion appendix} only to determine the sign of $d\tilde{\mathcal E}/dq$ as $q\to0$, rather than as a numerical approximation at the finite values of $q$ shown in the figures.

\end{appendices}

\end{document}